\documentclass[twocolumn]{aastex631}

\shorttitle{Fluorine Abundances in J-, N-, and R-Type Carbon Stars}
\shortauthors{Brady et al.}
\graphicspath{{./}{figures/}}

\usepackage{natbib}
\usepackage{xcolor}
\usepackage{amsmath}

\def\teff{\mbox{T$_{\rm eff}$}}
\def\logg{\mbox{log~{\it g}}}

\DeclareUnicodeCharacter{2212}{-}

\begin{document}

\title{Fluorine Abundances in J-, N-, and R-Type Carbon Stars}

\author[0000-0003-3271-9434]{K. E. Brady}
\altaffiliation{Visiting Astronomer at the Infrared Telescope Facility, which is operated by the University of Hawaii under contract 80HQTR19D0030 with the National Aeronautics and Space Administration.}
\affiliation{Monterey Institute for Research in Astronomy, Marina, CA}
\affiliation{Department of Astronomy, Indiana University, Bloomington, IN}

\author[0000-0002-3007-206X]{C. A. Pilachowski}
\affiliation{Department of Astronomy, Indiana University, Bloomington, IN}

\author[0000-0002-0475-3662]{Z. G. Maas}
\affiliation{Department of Astronomy, Indiana University, Bloomington, IN}



\begin{abstract}
We determine the abundance of fluorine in ten Galactic carbon stars (two N-type, six R-type, and two J-type) with C/O ratios $\geq$1.1 using spectra obtained with the high-resolution spectrograph iSHELL (R$\sim$75,000) on the 3-meter NASA Infrared Telescope Facility (IRTF). Abundances are derived from the (1-0) R9 2.3358 µm feature of the HF molecule. No significant [F/Fe] enhancement above 1 dex is observed, but moderate enhancements are detected in the R stars. We report the first determinations of fluorine abundances in R-type stars, and while these objects appear moderately enhanced in fluorine, their abundances are consistent within 1$\sigma$ of the Galactic distribution of fluorine traced by normal giants in the solar neighborhood. The observed J-type stars exhibit lower fluorine abundances relative to their C/O ratios compared to N-type carbon stars. Additionally, they display lower fluorine abundances than their potential precursors, the R-type stars. Finally, we derive the fluorine abundance for the low-metallicity ($−2 < [Fe/H] < −1$) carbon star HD 189711 ([Fe/H]=$-1.15$) of [F/Fe] = 0.89, which agrees with asymptotic giant branch (AGB) yield predictions at low metallicity. 
\end{abstract}



\section{INTRODUCTION}\label{intro}
The fragile nature of the lone stable isotope of fluorine, $^{19}$F, makes the light, odd-Z element a useful probe of the processes occurring in stellar interiors. The dominant source of $^{19}$F remains uncertain, and multiple production sites have been proposed: thermal-pulsing asymptotic giant branch (AGB) stars \citep{Forest92, Jor92}, the $\nu$-process in core-collapse supernovae \citep{Woos88}, Wolf–Rayet stars \citep{Mey00}, rapidly rotating massive stars \citep{Limongi18, Pran18}, and novae \citep{Olive19}. Currently, proof of fluorine production has only been confirmed in AGB stars \citep{Jor92, Utt08, Abia09, Abia10, Abia15, Abia19, Lucatello11}.

Stars on the AGB include low- and intermediate-mass stars (0.8 $<$ M $<$ 8 \(\textup{M}_\odot\)) that evolve to populate the AGB after He exhaustion. These giants have degenerate CO cores surrounded by He- and H-burning shells, separated by a thin layer rich in He, known as the He intershell \citep{busso99,herwig05}. A cool, convective envelope expands outwards and is eroded by strong stellar winds while on the AGB \citep{busso99,herwig05,stan07,Cristallo15}. In the AGB phase, deep convective currents following thermal instability of the helium-burning shell dredge up carbon-rich material in what is known as third dredge-up (TDU) events, increasing the observed C/O ratio in the photosphere of the star \citep{busso99,herwig05,karakas10}. Over time, the C/O ratio increases along the spectral sequence of M-MS-S-SC-C(N), with carbon stars having a carbon-to-oxygen ratio greater than unity \citep{Abia03}. There are several classes of carbon stars that include intrinsic carbon stars that owe their C enrichment to the repetitive thermal pulses (TPs) and TDUs while on the AGB and extrinsic carbon stars that obtain carbon-rich material most likely during a mass transfer in a binary system or a mixing process that enhances the envelope with carbon \citep{Abia03,stan08,ventura09}.

In low-mass AGB stars, the majority of $^{19}$F production at solar metallicity occurs by the nuclear chain $^{14}\text{N}(\alpha,\gamma)^{18}\text{F}(\beta^+,\nu)^{18}\text{O}(p,\alpha)^{15}\text{N}(\alpha,\gamma)^{19}\text{F}$ during the He-burning TPs \citep{Forest92,Jor92}. During the interpulse period, neutrons are provided by $^{13}\text{C}(\alpha,n)^{16}\text{O}$ in the $^{13}$C pocket, and protons are produced via $^{14}\text{N}(n,p)^{14}\text{C}$ \citep{Lugaro04}. The $^{14}$N is previously enriched from the hydrogen-burning stage via the CNO cycle. The operation of the TDU events brings the synthesized fluorine to the surface of the star. $^{19}$F is produced in AGB stars of all metallicities, with the most significant production occurring in low-metallicity AGB stars \citep{Cristallo09}. For comprehensive descriptions of $^{19}$F theory, see \citet{Lugaro04}, \citet{Cristallo14}, and \citet{Vescovi21}.

Recent chemical evolution studies have identified AGB stars as key contributors to the Galactic fluorine abundance and essential for reproducing observed fluorine trends at specific metallicities. \citet{Spit18} concluded that AGB stars dominate Galactic fluorine production, while \citet{Olive19} found these stars to be the primary source of the present-day fluorine abundance. Similarly, \citet{gris20} suggested AGB stars may explain the secondary behavior of fluorine at higher metallicities, and \citet{Womack23} predicted the cumulative AGB contribution to the Galactic fluorine budget to start at [Fe/H] $\approx$ $-1$, becoming increasingly important at high metallicity. At lower metallicities, other sources are required. \citet{Kob11a} found that the contribution from AGB stars only becomes apparent at [Fe/H] $\gtrsim$ $−1.5$, while the $\nu$-process operating in core-collapse supernovae contributes to fluorine production at lower metallicities. \citet{gris25} confirmed the importance of rotating massive stars as fluorine producers at low metallicities using a stochastic chemical evolution model for the Galactic halo.  Additional fluorine abundance measurements at low metallicities are needed to further constrain these models.

The observed excess of fluorine in AGB stars relies heavily on measurements of AGB stars with a C/O ratio of $\sim$1. Currently, only two measurements of fluorine in Galactic AGB stars with C/O ratios above 1.2 have been reported in the literature, at 1.23 and 1.76 in \citet{Abia15}, leaving a gap in fluorine determinations at high C/O ratios. This is a critical regime to explore, as atmospheric models become increasingly uncertain near C/O$\sim$1 due to the complex computation of molecular continuum opacity, where different assumptions can result in markedly different model structure in the outer layers of the atmosphere \citep{Abia03}. Fluorine measurements at higher C/O ratios are therefore important both for minimizing model-dependent uncertainties associated with C/O$\sim$1 and for sampling more advanced stages of intrinsic carbon star evolution. Fluorine abundances at higher C/O ratios have been explored in CEMP stars \citep[e.g.,][]{schuler07, Lucatello11} and extragalactic AGB carbon stars \citep{Abia11, Abia15, Abia19}.

Carbon stars are difficult to analyze spectroscopically. The substantial overcrowding seen in carbon star spectra due to absorption from strong molecular bands makes any quantitative chemical analysis complex. In C-rich stars, the oxygen is bound up into mostly CO, resulting in leftover C and a high diversity of carbon-bearing molecules whose lines are heavily blended. Furthermore, there are additional challenges associated with determining the fluorine abundance in stars. Due to a lack of useful atomic fluorine lines, the HF molecule is often used as an indicator of fluorine abundance in cool atmospheres. The HF molecule possesses relatively low dissociation energy, which limits its detection in stars. Additionally, telluric lines in the near-infrared, where vibration–rotation HF lines are located, can pose challenges to abundance derivations.

In this study, we present F abundance measurements for 10 carbon-rich stars of spectral types N, R, and J. In Section \S\ref{obs} we describe the target selection, observations, and data reduction. Section \S\ref{analysis} details the spectral analysis including the line data, atmospheric parameters, abundance fitting, and results. We compare our results to theoretical models and literature measurements in \S\ref{discuss}. Finally, in Section \S\ref{conclusions} we summarize our main conclusions.

\section{OBSERVATIONS AND DATA REDUCTION}\label{obs}

\subsection{Target Selection}

Sample stars were chosen based on their C/O ratios from \citet{Kipper96}, \citet{Abia00}, \citet{Zamora09}, and \citet{Lambert86} being greater than or equal to 1.1. Fluorine abundances have not been previously measured for any of the sample stars, with the exception of V Aql, which was analyzed by \citet{Abia15}. The selected stars are bright, with the brightest having an apparent $K$ magnitude of $-0.36$. The final sample consists of 10 carbon stars (two N-type, six R-type, and two J-type).

\subsection{Observations}

We obtained high-resolution, near-infrared spectra of the sample stars with the iSHELL spectrograph \citep{Rayner22} at the 3-meter NASA InfraRed Telescope Facility (IRTF) on 15 August 2022, 09 April 2023, 10 April 2023, and 05 May 2023. The observations are summarized in Table \ref{table:1}. The spectrograph was configured with a slit width of 0.375'', producing high resolving power while minimizing saturation effects when observing bright stars. A spectral range of 2.18$-$2.47 $\mu$m was obtained using the Kgas mode, which includes the 2.3358 $\mu$m line of HF. Depending on the weather conditions on the observation date, three to seven spectra were acquired for each star to mitigate cosmic ray hits. The signal-to-noise ratio (S/N) varies widely due to the observing conditions.

\subsection{Data Reduction}

\begin{figure}
\epsscale{1.175}
\plotone{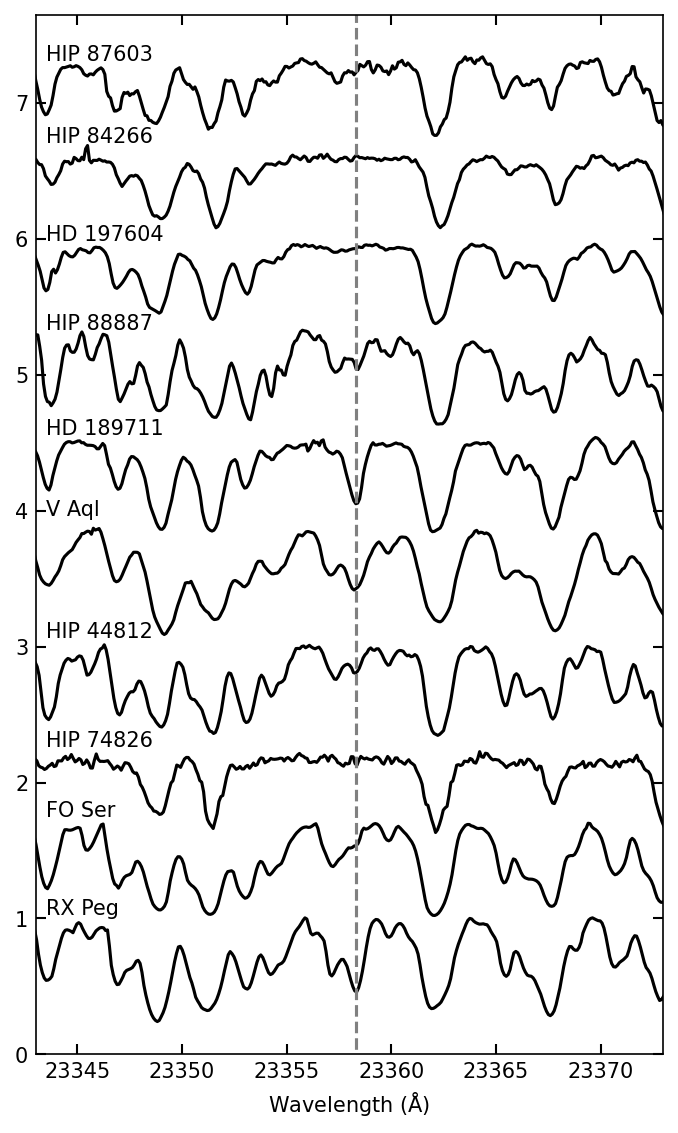}
\caption{The reduced spectra of the program stars. The scale is shown correctly for the bottom spectrum of RX Peg in the figure. The spectra above are shifted upward along the intensity scale between each spectrum to distinguish them. The HF R9 line at 23358 \AA \space is marked with the gray dashed line.}
\label{spectra}
\end{figure}

The data were reduced using Spextool version v5, which is an IDL-based spectral reduction program compatible with iSHELL that includes standard reduction tasks such as dark subtractions, flat-fielding, sky subtractions, order tracing and extraction, and wavelength calibrations using ThAr lamps \citep{Cushing04}. The HF line of interest lies in a region of the spectrum where two orders overlap. From seven observations of each star, for example, we have fourteen spectra, seven from each side of the detector. The spectra were normalized by dividing the observed spectrum by the fitted continuum, which was obtained using a cubic spline fit through the scipy.interpolate module. Then, the spectra were median combined using the \emph{scombine} task in IRAF with the avsigclip rejection algorithm, effectively removing any remaining cosmic-ray artifacts. When possible, an A0V star was observed for program stars for telluric correction removal (V Aql, HIP 44812, HIP 74826, HIP 87603, HIP 88887, and HD189711). Telluric lines were removed using the IRAF task \emph{telluric} and the corresponding A0V star for each program star, when available. For the program stars for which a telluric standard star could not be observed due to the weather conditions (FO Ser, RX Peg, HD197604, and HIP84266), telluric absorption line removal was completed using the beta version of the Spextool program \emph{Xtellcor\_model}\footnote{https://irtfweb.ifa.hawaii.edu/research/dr\_resources/}. \emph{Xtellcor\_model} uses atmospheric transmission spectra generated by the Planetary Spectrum Generator (PSG; \citealt{Vill18}) to determine the column densities that best fit the observed telluric absorption lines. The latter were then divided out using the best-fitting model spectrum. The region of the HF line was given special care during the telluric removal process. The curved iSHELL orders (due to the echelle blaze function) were straightened using the flat field spectral images. The final reduced spectra of the program stars are shown in Figure \ref{spectra}.

\begin{deluxetable*}{llccrrrlc}[t]
\tablecaption{Program Stars and Summary of Observations\label{table:1}}
\tabletypesize
\footnotesize
\tablehead{
\colhead{Star} & \colhead{Alt.} & \colhead{R.A.} & \colhead{Decl.} & \colhead{$K$\tablenotemark{a}} & \colhead{UT Date}  & \colhead{S/N} & \colhead{Spectral} \\
\multicolumn1c{} & \colhead{ID}  & \colhead{(2000)} & \colhead{(2000)} & \colhead{} & \colhead{} & \colhead{} & \colhead{Type}
}
\startdata
V Aql & HD 177336 & 19:04:24.15 & -05:41:05.4 & -0.36 & 15 August 2022  & 163 & N5 (1), N6 (2), N-type (10) \vspace{0.1cm}\\
HIP 87603 & HD 163838 & 17:53:42.49 & +64:06:56.6 & 7.91 & 15 August 2022 & 70 & R3 (3), R5 (4) \vspace{0.1cm} \\
HIP 84266 & HD 156074 & 17:13:31.24 & +42:06:22.8 & 5.29 & 05 May 2023 & 85 & R0 (7), R1 (5), R2 (1), R-hot (10) \vspace{0.1cm} \\ 
FO Ser & HD 168227 & 18:19:21.81 & -15:36:46.1 & 2.89 & 09 April 2023 & 226 & J4 (1), J-type (10) \vspace{0.1cm} \\ 
RX Peg & HD 208526 & 21:56:22.34 & +22:51:42.6 & 2.32 & 10 April 2023 & 200 & J4.5 (1), J-type (10) \vspace{0.1cm} \\
HIP 88887 & HD 166097 & 18:08:45.40 & +09:27:07.8 & 5.13 & 15 August 2022 &  90 & R4 (3), R5 (4), J5 (7), R-hot (10) \vspace{0.1cm} \\
HIP 44812 & HD 78278  & 09:07:57.12 & +21:35:12.8 & 6.53 & 05 May 2023  & 120 & R6 (3), R5 (4), J4 (7), R-hot (10) \vspace{0.1cm} \\
HIP 74826 & BD+30 2637  &15:17:32.13 & +29:36:10.2 & 7.42 & 05 May 2023 & 50 & R0 (2), R-hot (10) \vspace{0.1cm} \\
HD 197604 & HIP 102292  & 20:43:34.98 & +35:04:22.7 & 6.49 & 10 April 2023 & 170 & R4 (8), R3 (9) \vspace{0.1cm} \\
HD 189711 & HIP 98538 & 20:01:03.79 & +09:30:51.2 & 3.84 & 15 August 2022 &  130 & R8, N6  (8)\vspace{0.1cm} \\
\enddata
\tablenotetext{a}{$K$ magnitudes from the SIMBAD database.}
\begin{minipage}{18cm}
\vspace{0.1cm}
\vspace{0.1cm}
\small  References for spectral type: (1) \citet{Barn96}; (2) \citet{Shane28}; (3) \citet{Sanford44}; (4) \citet{Van58}; (5) \citet{Keenan41}; (7) \citet{Yamashita75}; (8) \citet{Kipper96}; (9) \citet{Yamashita67}; (10) \citet{Abia22}.
\end{minipage}
\label{table:1}
\end{deluxetable*}

\section{ANALYSIS AND RESULTS}\label{analysis}
\subsection{Line Data}

The line list was created using the atomic and molecular line list generator \texttt{linemake} \citep{placco21}. For the 23358.329 \AA \space (1-0) R9 feature of HF we adopted the excitation potential $\chi = 0.227$ eV from \citet{decin00}, the HITRAN database \citep{Roth13}, and \citet{Jon14}, log $gf$=$-3.962$ from \citet{Jon14}, and dissociation energy of 5.869 eV from \citet{sauval84}. For a review of how the molecular line data used in the analysis of the HF R9 line has historically varied and its impact on abundance results, see \citet{Brady24}. 

The HF R9 line at 23358 \AA \space is commonly used in fluorine determinations including those of AGB stars \citep[e.g.,][]{Abia09, Abia10}, as it is largely free from strong blending. We examined the HF R7, R11, R12, R13, R14, R15, R16, R18, and R19 lines in the stellar spectra to assess their suitability for abundance measurements. However, none of these lines were deemed viable for such purposes due to their occurrence in regions of significant telluric absorption, strong blending with absorption features of carbon-bearing molecules, and/or their intrinsic weakness in the observed stars.

\subsection{Atmospheric Parameters}

The effective temperatures, microturbulence values, and abundances of carbon, oxygen, and iron were adopted from the literature (see Table \ref{table:2}). The surface gravity was calculated using the standard equation for physical gravities:
\begin{multline}
  \logg_{\star} = 0.4 (M_{\rm K\star} + BC - M_{\rm Bol\sun}) + \logg_{\sun} \\ + 4 {\rm log} (\frac{\teff_{\star}}{\teff_{\sun}}) + {\rm log} (\frac{{\it m}_{\star}}{{\it m}_{\sun}}).
\end{multline}
Parallaxes are from \citet{Gaia23}, $K$ magnitudes are from SIMBAD\footnote{https://simbad.u-strasbg.fr/}, and temperatures are from the literature. The bolometric corrections, \emph{BC}, are estimated using the following formula derived by \citet{Kers10} for the bolometric corrections for C stars:
\begin{multline}
  BC_K = 1.70 + 1.35(J-K) - 0.30(J-K)^2
\end{multline}
defined for $J-K$ = 1.0 to 4.4. For the program stars with $J-K$ less than one, the bolometric corrections were estimated using the $(V-K)$ vs. $BC_K$ relation from \citet{Bessell98}, derived from model spectra. $J$, $V$, and $K$ magnitudes are from SIMBAD. 

To estimate the masses of the sample stars, we plotted luminosity against effective temperature using MIST\footnote{https://mist.science/} stellar evolutionary tracks \citep{Dotter16}. The closest evolutionary track to the temperature and luminosity of our star was used to determine the mass of the star. The luminosity for each star was derived from the $K$ magnitude obtained from SIMBAD, distances calculated using Gaia DR3 parallaxes \citep{Gaia16, Gaia23}, and bolometric corrections for carbon stars in the K band, based on the relation from \citet{Kers10}. The sample stars cover a mass range of approximately 1-3 M$_\odot$ (see Table \ref{table:2}).

\subsection{Model Atmospheres}
For the two warm R stars, HIP 84266 and HIP 74826, with T$_{eff}$ = 4750 K, model atmospheres were interpolated from the MARCS grid \citep{G+08}. At these temperatures, the models are less affected by strong molecular bands. For cooler temperatures (T$_{eff}$ $\leq$ 4100 K), where molecular formation dominates the spectra, the spherically symmetric hydrostatic COMARCS models were adopted, as detailed in \citet{Aringer09, Aringer19}. The model closest to the literature values in T$_{eff}$, log $g$, and C/O ratio was selected. The parameters of the selected COMARCS models are shown in Table \ref{table:2}.

\subsection{Abundance Fitting and Results}
\begin{figure}
\epsscale{1.175}
\plotone{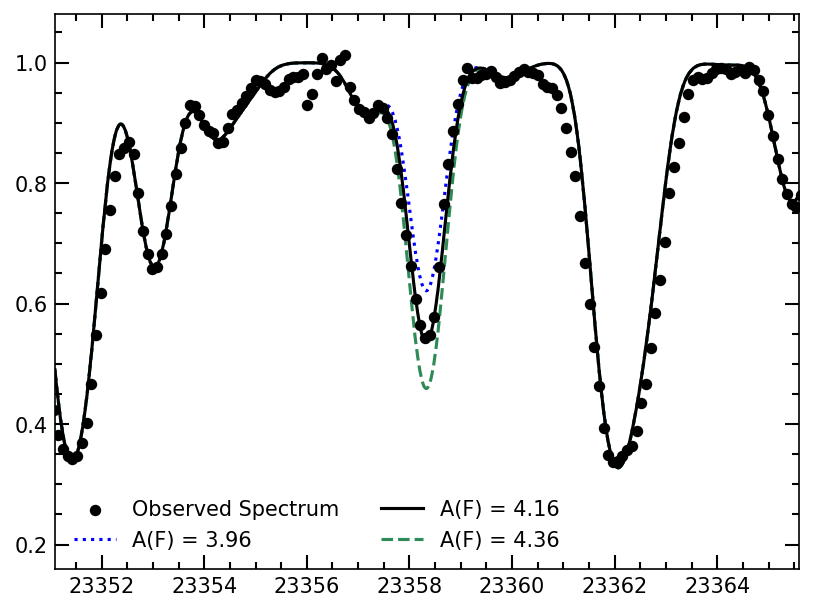}
\caption{The observed and synthetic spectra for the (1-0) R9 2.3358 $\mu$m feature of the HF molecule in HD 189711. Three syntheses are plotted in each panel, with the best fit being A(F) = 4.16.}
\label{sample_fit}
\end{figure}

Synthetic spectra were computed using the local thermodynamic equilibrium (LTE) spectral analysis code MOOG (\citealt{S73}, V. 2019). The synthetic spectra covering the region around the 2.3359 $\mu$m (1-0) R9 feature of HF were convolved with Gaussian profiles to fit the final reduced spectra. A sample of best-fit synthesis is shown in Figure \ref{sample_fit} for HD 189711.

Neighboring CO (2-0) and (3-1) vibration-rotation lines are included in the synthesis calculation. The (2-0) R25 line of $^{12}$C$^{17}$O is observed near the HF feature in all program stars. With the high resolution of the iSHELL spectrograph, the HF feature is resolved from this neighboring $^{12}$C$^{17}$O line, and the two are easily distinguished in the abundance analysis. 

The uncertainties in our abundance results primarily arise from two sources: observational uncertainties and uncertainties in the atmospheric parameters for the individual stars. The former were estimated through iterative adjustments in the smoothing of the synthetic spectra and fitting procedures until discernible discrepancies in abundance measurements were identified. To estimate the uncertainties in the atmospheric parameters, the sensitivity of the fluorine abundance to variations in each parameter was measured. The sensitivity of the fluorine abundance to different atmospheric parameters varies from star to star. Additionally, there is uncertainty in the position of the continuum and in the telluric correction. Combining these sources in quadrature results in uncertainties ranging from $\pm$0.2 to 0.4 dex. 

\begin{figure}
\epsscale{1.175}
\plotone{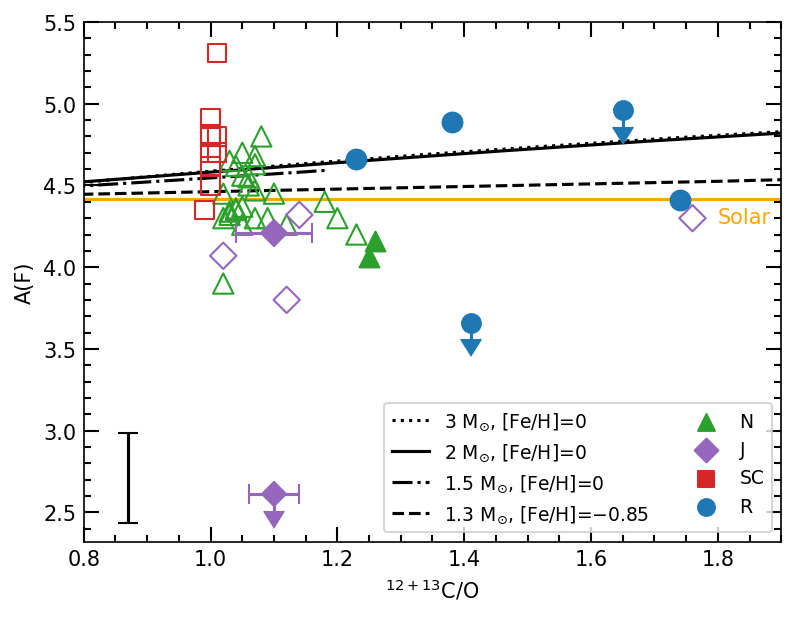}
\caption{Fluorine abundance versus $^{12+13}$C/O ratio for our program stars with measurements from the literature. The spectral type is denoted by color and shape. A typical error bar is indicated. Our program stars are shown with filled symbols, and literature measurements from \citet{Abia15,Abia19} are indicated with open symbols. Upper limits are marked with arrows. FRUITY model predictions are overplotted, with different line styles indicating stellar mass and metallicity. The solar fluorine abundance of $A(F)_\odot\ = 4.42$ from \citet{Lodders09} is shown with a horizontal line. The uncertainty in the C/O ratio for the J stars stems from calculating the C/O ratio using the values adopted in \citet{Abia00} for atmospheric modeling.}
\label{CO}
\end{figure}

The final fluorine abundances and associated uncertainties for each star are listed in Table \ref{table:3}. No fluorine was detected in HIP 74826, and an upper limit was determined for HIP 84266, likely due to their high effective temperatures of 4750 K and the low dissociation energy of the HF molecule. Upper limits are also provided for FO Ser and HD 197604, both of which are sufficiently cool for the detection of the HF molecule. The fluorine abundance versus C/O ratio for our program stars and measurements from the literature are shown in Figure \ref{CO}. Model predictions from the FRANEC Repository of Updated Isotopic Tables \& Yields (FRUITY) database\footnote{http://fruity.oa-teramo.inaf.it/} \citep{Cristallo11, Cristallo15} are also shown in Figure \ref{CO} and are discussed further in Section \ref{discuss}.


Our results include two additional fluorine measurements at C/O ratios higher than those reported in the literature for Galactic N-type stars. N-type stars are the intrinsic consequence of carbon being continuously mixed into the stellar envelope during the TDU following each TP \citep{Abia03}. Along with SC-type stars, N-type stars are responsible for the observed evidence of fluorine production in AGB stars \citep{Abia15,Abia19}. In our N-type stars with C/O ratios of 1.25 and 1.26, we find fluorine abundances below the solar fluorine abundance \citep[$A(\mathrm{F})_\odot = 4.42$][]{Lodders09}. No fluorine enhancements similar to those observed in N-type stars with C/O ratios $\sim$1 are detected.

Similar to the findings of \citet{Abia15}, our J-type carbon stars show no F enhancements. These stars have low fluorine abundances for their C/O ratios compared to N-type carbon stars. 

We report the first determinations of fluorine in R-type stars. Potential moderate fluorine enhancements (in [F/Fe]) are detected in the R-type stars HIP 87603, HIP 88887, and HIP 44812. Upper limits are reported for R-type stars HIP 84266 and HD 197604, with the upper limit derived for HIP 84266 notably higher than the solar fluorine abundance. Overall, no significant fluorine enhancement greater than 0.6 dex is observed in our sample of R-type carbon-rich stars.

Only AGB stars of 2-4 M$_\odot$ can contribute significantly to the fluorine budget, as fluorine is destroyed by alpha captures when temperatures exceed 2.5$\times$10$^8$ K and proton capture at the base of the convective envelope in stars of 4-7 M$_\odot$ \citep{Gallino10}. The program stars, with estimated masses of $\sim$1.5$-$3, exhibit a spread of fluorine abundances, ranging from nondetection to possible fluorine enhancements up to [F/Fe] = 0.89.

One star in our sample, V Aql, was previously analyzed by \citet{Abia15}, who derived a fluorine abundance of A($F$) = 4.26. In this study, we derive a slightly lower value of A($F$) = 4.06 $\pm$ 0.39. \citet{Abia15} reports a typical uncertainty of $\pm$0.40 dex and a conservative total error of $\pm$0.45 dex for fluorine abundances in their sample of carbon stars. Both \citet{Abia15} and this study adopted stellar parameters (T$_{eff}$, log $g$, [Fe/H], $\xi$, and CNO abundances) from \citet{Lambert86}. The difference in the derived fluorine abundance may stem from the different models used in the analyses. \citet{Abia15} employed C-rich MARCS models in their analysis. Additionally, V Aql is of variable star class SRb \citep{Lambert86} and stellar variability may contribute to differences in the abundance measurements. Nevertheless, the difference in the abundance determinations is only 0.20 dex, and our abundances agree within the precision of our studies.

\begin{deluxetable*}{lcccccccccccccccc}[ht]
\tablecaption{Stellar Parameters and Atmosphere Models\label{table:2}}
\tablehead{
\colhead{} & \colhead{}  & \multicolumn{5}{c}{Adopted}& \colhead{} & \colhead{} & \multicolumn{2}{c}{Derived} & \colhead{}  & \multicolumn{5}{c}{COMARCS Model Parameters}   \\
\cline{3-8}
\cline{10-11}
\cline{13-17}
\multicolumn2c{Star} & \colhead{$T_{eff}$ (K)} & \colhead{A(C)} & \colhead{A(O)} & \colhead{A(Fe)} & \colhead{$\xi$ km s$^{-1}$)} & \colhead{Ref.\tablenotemark{a}} & \colhead{} & \colhead{log $g$} & \colhead{Mass} & \colhead{} & \colhead{$T_{eff}$ (K)} & \colhead{log $g$} & \colhead{A(C)} & \colhead{A(O)} & \colhead{A(Fe)} 
}
\startdata
V Aql & & 2610 & 8.82 & 8.72 & 7.56& 2.0 &4 & & -0.5 & 3.0 & & 2600 & -0.5 & 8.9491 & 8.8029 & 7.563 \vspace{0.1cm} \\
HIP 87603 & & 4100 & 8.60 & 8.36 &6.93 &2.3 &3 & & 1.5 & 1.5 & & 4100 &1.5 & 8.8443 & 8.8029 &7.563  \vspace{0.1cm} \\
HIP 84266 & & 4750 & 8.78 & 8.56 & 7.35 & 2.4&3 & & 2.5 & 2.0 & & - & -& -& -& - \vspace{0.1cm} \\
FO Ser & & 2600 & 8.96 & 8.92& - & 3.0 & 2&  & -0.5 & 1.0 & & 2600 &-0.6  & 8.8443 & 8.8029 &7.563 \vspace{0.1cm} \\
RX Peg & & 2890 & 8.96 & 8.92& - & 3.0 &2&  & -0.5 & 1.0 & & 2900 & -0.3 & 8.9491 & 8.8029 & 7.563  \vspace{0.1cm} \\
HIP 88887 & & 3950 & 8.80 & 8.66 &7.36& 3.0 &3&  & 1.5 & 1.5 & & 4000 &1.5 & 8.8443 & 8.8029 &  7.563\vspace{0.1cm} \\
HIP 44812 & & 3950 & 8.75 & 8.66& 7.42& 3.0 &3& & 1.5 & 1.5 & & 4000 & 1.5 & 8.8443 & 8.8029 & 7.563 \vspace{0.1cm} \\
HIP 74826 & & 4750 & 8.43 & 8.36&7.15 & 1.5& 3&  & 2.5 & 2.0 & & - & -& -& - & -  \vspace{0.1cm} \\
HD 197604 & & 4000 & 8.41 & 7.0& 6.56& 3.0 &1& & 1.5 & 1.0 & & 4000 & 1.5&  8.4491 &  8.3029 & 7.063 \vspace{0.1cm} \\
HD 189711 & & 3100 & 8.36 & 7.0&6.31 & 3.0 &1& & 0.0 & 1.0 & & 3100 & 0 &  8.9222 &  8.8029 & 7.563 \vspace{0.1cm} \\
\enddata
\tablenotetext{a}{References for adopted parameters: (1) \citet{Kipper96}; (2) \citet{Abia00}; (3) \citet{Zamora09}; (4) \citet{Lambert86}.}
\tablecomments{The iron abundance in FO Ser and RX Peg has not been determined in the literature. The A(Fe) and A(C) abundances for HD 197604 and HD 189711 (from \citealt{Kipper96}) and A(Fe) for V Aql (from \citealt{Lambert86}) are obtained using the solar abundances $A(Fe)_\odot\ = 7.46$ and $A(C)_\odot\ = 8.46$ from \citet{Asplund21}, along with the reported [Fe/H] and [C/Fe] abundances.}
\end{deluxetable*}

\begin{deluxetable*}{lcccrr}[t]
\tablecaption{Fluorine Abundances \label{table:3}}
\tablehead{
\colhead{Star} & \colhead{$^{12+13}$C/O} & \colhead{$^{12}$C/$^{13}C$} & \colhead{Ref.\tablenotemark{a}} &  \colhead{A(F)} & \colhead{[F/Fe]\tablenotemark{b}} 
}
\startdata
V Aql & 1.25 &82& 4 & 4.06$\pm$0.39 & $-$0.56  \vspace{0.1cm}\\
HIP 87603 & 1.74 &9& 3 & 4.41$\pm$0.24 & 0.52 \vspace{0.1cm} \\
HIP 84266 & 1.65 &7& 3 & $<$4.96 & $<$0.65 \vspace{0.1cm} \\
FO Ser & 1.10 &13& 2 & $<$2.61 &- \vspace{0.1cm} \\
RX Peg & 1.10 &8& 2 & 4.21$\pm$0.26 & -  \vspace{0.1cm} \\
HIP 88887 & 1.38 &5& 3 & 4.89$\pm$0.23 & 0.57 \vspace{0.1cm} \\
HIP 44812 & 1.23 &5& 3 & 4.66$\pm$0.32 & 0.28  \vspace{0.1cm} \\
HIP 74826 & 1.17 & 20&3 & No detection & No detection \vspace{0.1cm} \\
HD 197604 & 1.41 & 4&1 & $<$3.66 & $<$0.14  \vspace{0.1cm} \\
HD 189711 & 1.26 & 6&1 & 4.16$\pm$0.22 & 0.89 \vspace{0.1cm} \\
\enddata
\tablenotetext{a}{References for C/O and $^{12}$C/$^{13}C$ ratios: (1) \citet{Kipper96}; (2) \citet{Abia00}; (3) \citet{Zamora09}; (4) \citet{Lambert86}. The A(C) and A(O) values adopted for atmospheric modeling in \citet{Abia00} are used to determine the C/O ratio.} 
\tablenotetext{b}{[F/Fe] calculated from the derived A(F) values using $A(F)_\odot\ = 4.42$ from \citet{Lodders09}. The Fe abundance of FO Ser and RX Peg has not been determined in the literature. Therefore, [F/Fe] cannot be determined for these stars.}
\end{deluxetable*}

\section{DISCUSSION}\label{discuss}
\begin{figure}
\epsscale{1.175}
\plotone{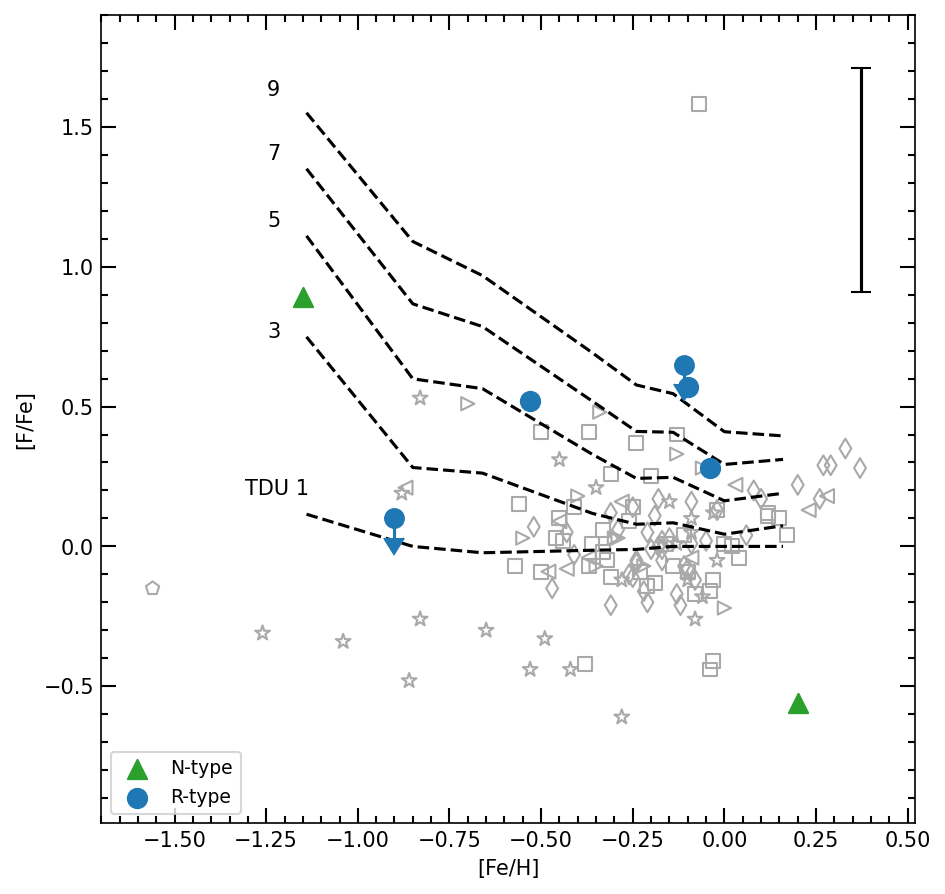}
\caption{[F/Fe] vs. [Fe/H] for program stars of spectral type R and N with measurements from the literature. Dashed lines are FRUITY [F/Fe] predictions as a function of metallicity for a 2 M$_{\sun}$ AGB star with V$_{rot}$=0 and a standard $^{13}$C pocket. Models begin at the first TDU and end at the ninth. The N-type star HD 189711 ([Fe/H]=$-1.15$) has also been classified as an R and CH/Ba-type star. Abundances for giants are taken from \citet{li13} (pentagons), \citet{PP} (squares), \citet{Guer19} (stars), \citet{Ryde20} (left-pointing arrows), the \citet{Jon17} data reanalyzed by \citet{Ryde20} (diamonds), and \citet{Brady24} (right-pointing arrows).}
\label{theoretical_gce}
\end{figure}


We compare the observed fluorine abundances in our sample stars to theoretical models taken from the FRUITY database. These models are calculated with the FUll-Network (FUN) stellar evolution code \citep{Straniero06, Cristallo09}. In Figure \ref{CO}, model predictions of A(F) as a function of C/O are shown for 3, 2, and 1.5 M$_\odot$ models with solar composition. The solar metallicity models are generally consistent with the R star abundances derived in our sample. The 2 and 3 M$_\odot$ models produce similar fluorine abundances over the range of C/O values shown. For comparison with HD 197604, the lowest-mass available FRUITY model (1.3 M$_\odot$) at [Fe/H] = $-0.85$ is also included. The derived upper limit for HD 197604 lies below the FRUITY model prediction.

For comparison with HD 197604, we also include the lowest-mass available FRUITY model (1.3 M$_\odot$) at [Fe/H] = −0.85.

Figure \ref{theoretical_gce} presents [F/Fe] versus [Fe/H] for our R- and N-type program stars, while J-type stars in our sample lack iron abundance measurements in the literature. FRUITY [F/Fe] predictions as a function of metallicity for a 2 M$_{\sun}$ AGB star with an initial rotation velocity of zero and a standard $^{13}$C pocket are shown with dashed lines for different TDUs. The models shown start with the composition from the first TDU and continue through the third, fifth, seventh, and ninth TDUs. The R stars appear to have undergone multiple TDU events.

One of the N-type stars, V Aql, falls below the model predictions, in a region more commonly occupied by J stars (see Fig. 2 in \citealt{Abia15}). The other N-type star, HD 189711 ([Fe/H]=$-1.15$), which has also been classified as an R star and a CH/Ba-type star, exhibits a [F/Fe] ratio between the FRUITY model [F/Fe] predictions of the second and fourth TDU events, similar to the extrinsic Ba/CH stars studied by \citet{Abia19}. 

The R-type stars in our sample are consistent within 1$\sigma$ of the Galactic distribution of fluorine traced by red giant stars in the solar neighborhood. In Figure \ref{theoretical_gce}, the derived fluorine abundances are also compared to normal giants from the literature. Abundance measurements from the literature, including those from \citet{li13}, \citet{PP}, \citet{Guer19}, \citet{Ryde20}, the data from \citet{Jon17} that \citet{Ryde20} reanalyzed, and \citet{Brady24} are scaled to align with the molecular data and solar fluorine abundance used in this study (A($F$)$_\odot\ = 4.42$ from \citealt{Lodders09}). The R stars lie toward the higher end of the abundance trends traced by normal giants across low to solar metallicities. Early R stars are known to look similar to the normal K giants \citep{Abia03}.

The R stars in our sample are early (or hot) R stars, whose origin remains a mystery. On an H-R diagram they are located in the region of the red clump, implying they are core-He burning stars that are not on the AGB \citep{Zamora09}. These stars may have envelopes enriched with carbon through a He flash \citep[e.g.,][]{Mengel76}, which is supported by the lack of $s$-process elements that are expected in N-type carbon stars. However, such mixing has not yet been reproduced by models \citep{Zamora09}. Additionally, the carbon isotopic ratios observed in the sample R stars are well below the lowest values expected after the first dredge up occurs on the RGB and the thermally pulsing phase on the AGB \citep{Zamora09}. If their formation mechanism is mass transfer in a binary system, the AGB star losing mass may not have experienced many dredge-up episodes. Our fluorine abundance measurements, when compared with the FRUITY models, suggest that the donor stars would have likely undergone few, if any, TDU episodes.

The origin of J-type stars remains equally uncertain. \citet{Abia00} measured $s$-process element abundances in Galactic J stars, finding an absence of Tc and no $s$-enrichment, which indicates that these stars are not experiencing TDU events. However, J stars exhibit variability and have luminosities similar to N-type stars, which would suggest they are on the AGB \citep{Abia03}. It has been proposed in the literature that J-type stars may be the evolutionary descendants of R stars \citep{Abia00, Abia03}. In this scenario, J stars are AGB stars that, due to their low mass (1$-$2 M$_\sun$), do not experience TDU episodes. Similar to R stars, J stars may achieve carbon enrichment through mixing events during a He flash \citep{Abia03}. In our sample, the three R stars with derived fluorine abundances have an average [F/Fe] of $+0.46$, compared with [F/Fe] = $-0.13$ for the four J stars from \citet{Abia15}. Upper limits are excluded from the mean, as is our J star for which A(F) is derived, but no Fe abundance has been determined in the literature. Additional observations are needed to confirm this trend.


As noted in Section \ref{intro}, the highest fluorine enhancements are expected at low metallicity \citep{Cristallo14}. In theory, fluorine enhancement primarily depends on the TDU episodes, the effectiveness and frequency of which are contingent upon the initial metallicity of the star, the initial mass, and the mass-loss rate \citep{Abia09}. Lower metallicities typically correspond to deeper TDU episodes \citep{Abia09}. We report a fluorine abundance measurement for the low-metallicity ($-2 < [Fe/H] < -1$) carbon star HD 189711 ([Fe/H]=$-1.15$) of [F/Fe] = 0.89. The derived abundance follows the expected trends of fluorine in the FRUITY models at low metallicity.

\section{SUMMARY AND CONCLUSIONS}\label{conclusions}

Fluorine abundances have been determined for a sample of carbon stars of spectral type N, R, and J using high-resolution infrared spectra. The main conclusions are summarized as follows: 

\begin{enumerate}
    \item No significant fluorine enhancement above 1 dex is observed in our sample of carbon-rich stars. Possible moderate enhancements are detected in the R stars.
    \item We present the first determinations of fluorine abundances in R-type stars. Although the R stars in our sample appear moderately enhanced in fluorine, their abundances are consistent within 1$\sigma$ of the Galactic distribution of fluorine traced by red giant stars in the solar neighborhood.
    \item The observed J-type stars have lower fluorine abundances for their C/O ratios when compared to N-type carbon stars. This trend is consistent with the idea that J-type stars, if they are indeed on the AGB, may not undergo TDU events. The J-type stars in our sample may have lower fluorine abundances than their potential precursors, the R-type stars.    
    \item We derive the fluorine abundance for HD 189711 ([Fe/H]=$-1.15$) of [F/Fe] = 0.89, which agrees with FRUITY model predictions at low metallicity. 

\end{enumerate}

\vspace{5mm}
\facility{IRTF (iSHELL)}


\software{MOOG \citep[][V. 2019]{S73}, IRAF \citep{tody86, tody93}, Spextool \citep{Cushing04}, matplotlib \citep{hunter07}, numpy \citep{harris20}}

\section{Acknowledgements}
K.E.B. thanks the Friends of MIRA for their support. C.A.P. gratefully acknowledges support from the Daniel Kirkwood endowment at Indiana University. Z.G.M. is partially supported by a NASA ROSES-2020 Exoplanet Research Program grant (20-XRP202-0125). We thank Adwin Boogert for the telluric correction removal with the program \emph{Xtellcor\_model} and the staff of the NASA IRTF for their assistance in obtaining these observations. This work has made use of data from the European Space Agency (ESA) mission {\it Gaia} (\url{https://www.cosmos.esa.int/gaia}), processed by the {\it Gaia} Data Processing and Analysis Consortium (DPAC, \url{https://www.cosmos.esa.int/web/gaia/dpac/consortium}). Funding for the DPAC has been provided by national institutions, in particular the institutions participating in the {\it Gaia} Multilateral Agreement. 

\bibliographystyle{aasjournal}



\end{document}